 \documentclass[final,3p,times]{elsarticle}

\usepackage{amssymb}
\usepackage{amsmath}

\usepackage{lineno}

\usepackage{url}

\journal{New Astronomy}

\begin{document}


\begin{frontmatter}



\title{Discovery, photometric follow-up and analysis of periodic variability and system parameters of WZ Sge-type dwarf nova TCP~J05415572-2308340} 


\author[label1,label2]{A. N. Tarasenkov\corref{cor1}}
\cortext[cor1]{Corresponding author.}
\ead{tarasenkov@inasan.ru}
\author[label3]{S. V. Nazarov}
\author[label4,label5,label6]{F.-J. Hambsch}
\author[label2]{T. V. Migal}
\author[label7]{K. V. Sokolovsky}
\author[label8,label9]{S. A. Korotkiy}
\author[label8]{E. Saveleva}
\author[label2,labels]{S. Yu. Shugarov}
\author[labels2]{O.V.Vozyakova}
\author[label10]{G. M. Hamed}
\author[label10]{A. M. Abdelaziz}
\author[label11]{I. E. Molotov} 
\author[label10]{M. S. Aboueisha}
\author[label10]{A. Abulwfa}
\author[label10]{M. Abdelkareem}
\author[label12]{M. S. Odeh}
\author[label13]{P. Starr}
\author[label14]{H. Itoh}
\author[label14]{M. Moriyama}
\author[label14]{M. Funada}
\author[label15,label16]{Y. Tampo}
\affiliation[label1]{organization={Institute of Astronomy  of the Russian Academy of Sciences},
            addressline={Pyatnitskaya st., 48}, 
            city={Moscow},
            postcode={119017}, 
            country={Russia}}
\affiliation[label2]{organization={Sternberg Astronomical Institute, Lomonosov Moscow State University},
            addressline={Universitetsky pr., 13}, 
            city={Moscow},
            postcode={119234}, 
            country={Russia}}
\affiliation[label3]{organization={Crimean Astrophysical Observatory},
            city={Nauchnij},
            postcode={298409}, 
            country={Crimea}}
\affiliation[label4]{organization={Vereniging Voor Sterrenkunde (VVS)},
            addressline={Zeeweg 96}, 
            city={Brugge},
            postcode={8200}, 
            country={Belgium}}
\affiliation[label5]{organization={Groupe Europ\'{e}en d'Observations Stellaires (GEOS)},
            addressline={23 Parc de Levesville}, 
            city={Bailleau l'Ev\^{e}que},
            postcode={28300}, 
            country={France}}
\affiliation[label6]{organization={Bundesdeutsche Arbeitsgemeinschaft f\"{u}r Ver\"{a}nderliche Sterne (BAV)},
            addressline={Munsterdamm 90}, 
            city={Berlin},
            postcode={12169}, 
            country={Germany}}
\affiliation[label7]{organization={Department of Physics \& Astronomy, Texas Tech University},
            addressline={Box 41051}, 
            city={Lubbock},
            postcode={TX 79409-1051}, 
            country={USA}}
\affiliation[label8]{organization={Astroverty}, 
            city={Nizhny Arkhyz},
            state={Karachay-Cherkessia},
            country={Russia}}
\affiliation[label9]{organization={Ka-Dar}, 
            city={Nizhny Arkhyz},
            state={Karachay-Cherkessia},
            country={Russia}}
\affiliation[labels]{organization={Astronomical Institute of the Slovak Academy of Sciences},
            city={Tatransk\'{a} Lomnica},
            postcode={059 60}, 
            country={The Slovak Republic}}
\affiliation[labels2]{organization={Institute of Physics, Faculty of Science, \v{S}af\'{a}rik University}, 
            city={Ko\v{s}ice},
            postcode={040 11},
            country={The Slovak Republic}}
\affiliation[label10]{organization={National Research Institute of Astronomy and Geophysics (NRIAG)},
            addressline={Helwan}, 
            city={Cairo},
            postcode={11421}, 
            country={Egypt}}
\affiliation[label11]{organization={Keldysh Institute of Applied Mathematics, Russian Academy of Sciences},
            addressline={Miusskaya sq., 4}, 
            city={Moscow},
            postcode={125047}, 
            country={Russia}}
\affiliation[label12]{organization={International Astronomical Center (IAC)},
            city={Abu Dhabi},
            postcode={P.O. Box 45015}, 
            country={UAE}}
\affiliation[label13]{organization={Dubbo Observatory},  
            addressline={17L Camp Road},
            city={Dubbo},
            postcode={NSW 2830}, 
            country={Australia}}
\affiliation[label14]{organization={Variable Star Observers League in Japan (VSOLJ)},
            country={Japan}}
\affiliation[label15]{organization={South African Astronomical Observatory},
            addressline={PO Box 9, Observatory}, 
            city={Cape Town},
            postcode={7935}, 
            country={South Africa}}
\affiliation[label16]{organization={Department of Astronomy, University of Cape Town},
            addressline={Private Bag X3}, 
            city={Rondebosch},
            postcode={7701}, 
            country={South Africa}}

\begin{abstract}

We present the discovery, photometric follow-up, and analysis of the dwarf nova TCP J05415572-2308340, detected during its 2025 superoutburst by the New Milky Way survey. The outburst reached a peak magnitude of \(12^{m}.79\) in the \(g\)-band, with a total amplitude of \(\sim 7^{m}.9\). Analysis of archival data reveals a previous outburst in 2013, suggesting a supercycle of approximately 12 years.

Photometric monitoring over more than 20 days revealed a light curve characteristic of WZ Sge-type dwarf novae, showing an initial decline, a plateau phase, and a sharp drop to quiescence without observed rebrightenings. The superhump period during stage B increased linearly from \(0.0547\) to \(0.0554\) days, with a period derivative of \(\dot{P}/P = (5.36\pm0.2)\times10^{-5}\), the O-C diagram exhibits a parabolic behaviour expected for a steadily increasing superhump period.

Using empirical correlations, we estimate an orbital period of \(P_{\mathrm{orb}}\approx0.0540\) days. The derived system parameters are: secondary mass \(M_{\mathrm{rd}}\approx0.066M_{\odot}\), mass ratio \(q=0.083\), and binary separation \(a=0.57R_{\odot}\). The distance is estimated at \(\sim495\) pc from both photogeometric Gaia data and the Patterson absolute magnitude-period relation.

The extremely low secondary mass suggests that the donor star may be a brown dwarf, making this system a candidate period bouncer -- a cataclysmic variable that has evolved past the minimum orbital period. The combination of a long superoutburst recurrence time, a large outburst amplitude 
 ($7.88$ mag in $g$ band), absence of normal outbursts, short orbital period, and probable brown dwarf donor allow us to classify J0541 as a dwarf nova of WZ Sge subclass of SU UMa-type.

\end{abstract}


\begin{keyword}

Cataclysmic variables \sep 
Dwarf novae \sep 
Stars: individual: TCP~J05415572-2308340 \sep 
Techniques: photometry

\PACS 97.30.Qt \sep 97.10.Gz

\end{keyword}

\end{frontmatter}

\section{Introduction}
\label{Intro}
Cataclysmic variables (CVs) are close binary systems in which the companion star, filling the Roche lobe, supplies material to the white dwarf~\citep{1996hecb.conf.....C}. Dwarf novae are a subclass of CVs -- systems consisting of a non-magnetic white dwarf and a low-mass star with an orbital period typically ranging from $\sim$ 1 hour to 0.5 days~\citep{2024A&A...691A.249S,2026MNRAS.548ag514D}, which exhibit regular outbursts~\citep{Warner95}. Dwarf nova outbursts are primarily driven by a thermal limit-cycle instability within the accretion disk, where the disk alternates between a cool, low-viscosity quiescent state and a hot, high-viscosity outburst state as hydrogen ionizes and recombines around $10^4$ K. For systems below the period gap, this thermal instability couples with a tidally driven eccentric instability at the 3:1 resonance, which triggers superoutbursts by greatly enhancing tidal torques that rapidly drain the accumulated disk mass. Among short orbital period dwarf novae, WZ Sge-type objects stand out because they exhibit rare (once every few years or decades) superoutbursts with a huge amplitude (up to 8-10 magnitudes), whereas typical outbursts are usually absent~\citep{2015PASJ...67..108K,WZ_rev,2020PASJ...72...49T}. During superoutbursts, periodic brightness modulations, called superhumps, are observed.

To explain this behavior, Osaki~\citep{1996PASP..108...39O,2020AdSpR..66.1004H}. 
combined the thermal instability mechanism with the tidal instability (TTI model) discovered by Whitehurst~\citep{1988MNRAS.232...35W,1988MNRAS.233..529W}, thereby
explaining the origin of superhumps. Osaki emphasised that this model does not require intensified transport of matter from the secondary component during a superoutburst. In this model, the component mass ratio must satisfy $q=M_2/M_1< 0.25$.

Several stages of superhumps are distinguished. 

At the beginning of the outburst, \textit{early superhumps} are often present. They typically have a double-humped profile and a period very close to the orbital period of the system~\citep{Kato_early}. 

These are followed by \textit{ordinary superhumps}, whose period evolution is conventionally divided into three stages~\citep{Kato09}: stage A with a longer period, stage B with a systematically varying period, and stage C with a shorter period.

After stage C, the stage of  \textit{late superhumps} may persist while the star’s brightness typically drops by several magnitudes, but does not
yet reach a quiescent state; it continues to decline slowly, with irregular or quasi-periodic
brightness variations.
(see, for example~\cite{Kato09,Kato10,Kato12,Kato13,2023ApJ...954..135L,2026MNRAS.545f1964T}, the change in the superhumps period for various SU UMa-type dwarf novae).




Because of their rare outbursts, many WZ Sge-type dwarf novae remain undetected for many years.  However, during an outburst, they are easily detected even by small wide-field telescopes owing to their large outburst amplitudes~\citep{LipCV,Buckley}. 
Detecting dwarf nova outbursts is one of the main scientific goals of the New Milky Way (NMW) wide-field sky survey~\footnote{\url{https://scan.sai.msu.ru/nmw/}}. NMW is a North Caucasus-based survey system designed to detect optical transients brighter than $14^m$. The survey system consists of two small robotic telescopes based on 135-mm f/2.0 telephoto lenses and equipped with ST-8300M and STL-11000M CCD cameras without filters~\citep{Sokol2014}. The search for transient candidates is performed using an automated pipeline based on the \textsc{VaST} code~\cite{VAST}, and then the candidates are validated by an observing astronomer. All detected transient events are published in the CBAT “Transient Objects Confirmation Page”~\footnote{\url{http://www.cbat.eps.harvard.edu/unconf/tocp.html}} and the AAVSO VSX database~\citep{VSX}. This paper presents one of the dwarf novae discovered by the NMW survey -- TCP~J05415572-2308340 (hereafter J0541).

\section{Outburst detection and historical light curve analysis}
\label{Detect}
\begin{figure}[h]
\centering
\includegraphics[width=\textwidth, angle=0]{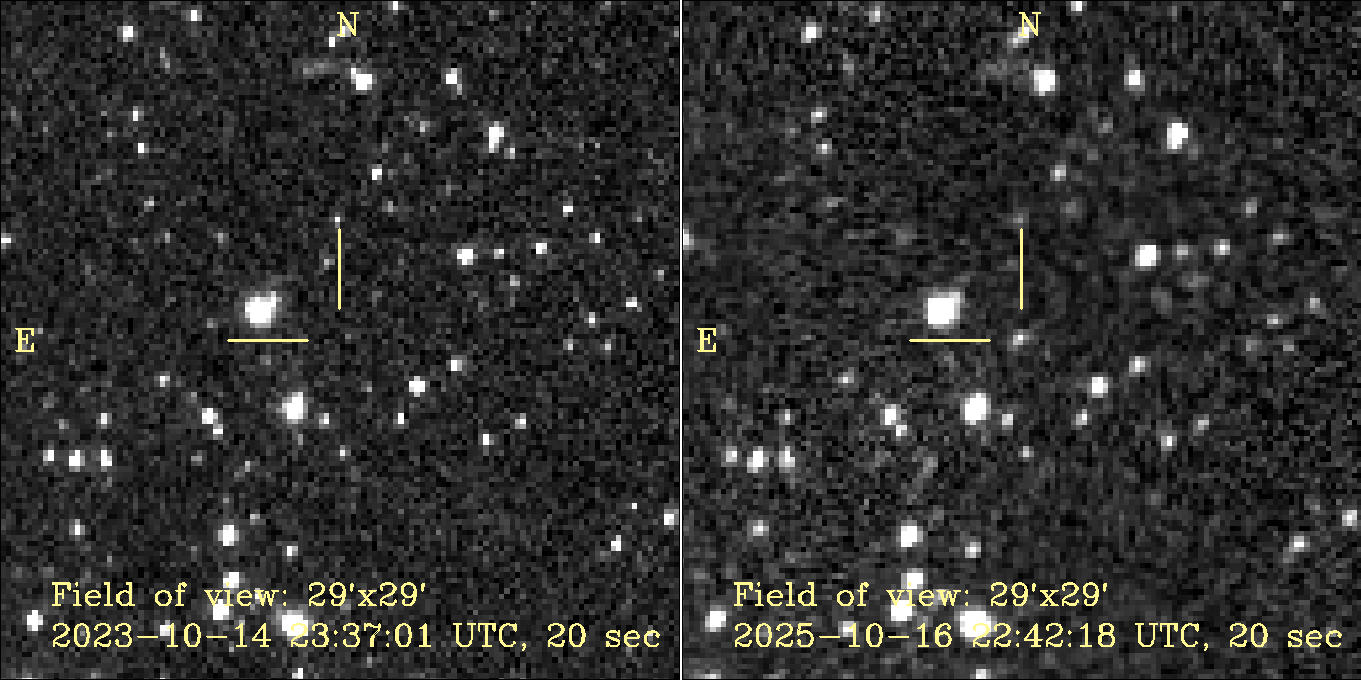}
\caption{Detection (right panel) and reference (left panel) frame cutouts obtained by NMW survey camera, showing the outburst of J0541.}\label{NMWframe}
\end{figure}

J0541 was detected in frames obtained on 2025-10-16.9465 UTC with the second NMW survey camera (equipped with an STL-11000M CCD) at J2000 coordinates RA 05:41:55.91, Dec -23:08:33.4.
The object had an unfiltered magnitude of $13^m.2$ and was independently detected by the ASAS-SN survey system~\citep{ASASSN1,ASASSN2} on 2025-10-18.17 UTC and designated as ASASSN-25ef~\footnote{\url{https://www.astronomy.ohio-state.edu/asassn/transients.html}}. J0541 was seen in an ASAS-SN frame obtained on 2025-10-15.4684 with a $g$-band magnitude of $13^m.1$. The detection and reference frames are shown in Fig.~\ref{NMWframe}. The transient was preliminarily classified as a cataclysmic variable candidate.

\subsection{Gaia Counterpart, Magnitudes and Distance}
\label{Gaiadist}
J0541 is identified with the faint source Gaia DR3 2963574610161432960, which has magnitudes of $G=20^m.649\pm0.011$, $G_{\rm BP}=20^m.546\pm0.117$, and $G_{\rm RP}=20^m.376\pm0.168$~\citep{GAIA3}. A parallax of $1.6186\pm0.9628$ mas and a proper motion of $3.224$ mas\,yr$^{-1}$ were reported for the object. Since the Renormalised Unit Weight Error (RUWE) value of $0.919$ is below the 1.4 threshold, the astrometric solution can be considered reliable~\citep{Gaia2,2020MNRAS.496.1922B,2024AJ....168..156C}.

Gaia EDR3 Distances catalogue~\citep{Gaiadist} provides significantly different values of geometric ($3839.83^{+2093.62}_{-1435.19}$ pc) and photogeometric ($494.39^{+18.85}_{-9.93}$ pc) distances for J0541. Since the geometric distance gives unrealistic absolute magnitude for a cataclysmic variable system, we used the photogeometric distance to estimate interstellar extinction. 

ZTF DR24 made three measurements near the peak of the 2025 outburst in both the $g$ and $r$ bands, 
from which we derived a colour index of $g-r=-0^m.36$. 
Combining the ASAS-SN peak $g$ magnitude of $12^m.79 \pm 0.01$ with this color index and using the Lupton transformation\footnote{\url{https://classic.sdss.org/dr4/algorithms/sdssUBVRITransform.php}}, we estimate the peak Johnson magnitude to be $V_{\rm max}=12^m.99$.

In the Pan-STARRS~\citep{PanSTARRS} data, J0541 has quiescent magnitudes of $g=20^m.67\pm0.15$, $r=20^m.93\pm0.05$, $i=20^m.92\pm0.04$, and $z=20^m.76\pm0.11$. Comparing the quiescent Pan-STARRS and peak ASAS-SN $g$ magnitudes gives a total outburst amplitude of $7^m.88\pm0.16$ in the $g$ band.

We derived a colour excess $E(B-V)=0^m.009$ using the \textit{MWDUST} code~\citep{MWDUST} with the \textit{Combined19} model, which is based on extinction maps from \cite{Drimmel03, Marshall06, Green19}.  Within the 68\% confidence interval of the distance estimate, the resulting extinction remains consistent. We used the transformation from~\cite{Tonry12}:

\begin{equation}\label{eq1}
V = 0.474 \cdot (g - r) + 0.006 + r
\end{equation}
to convert Pan-STARRS photometry to the Johnson $V$ band. The resulting dereddened quiescent magnitude is $V = 20^m.78 \pm 0.08$.

J0541 also corresponds to faint point UV-source GALEX J054155.8-230831 in GUVcat\_AIS catalogue~\citep{GALEX}, with NUV magnitude of $m_{NUV}=20^m.72\pm0.28$. No FUV magnitude is measured. Colour indices of J0541 using GALEX and Pan-STARRS~\citep{PanSTARRS} data are consistent with those of known cataclysmic variables taken from the GCVS~\citep{GCVS}.

\subsection{Archival light curve}
\label{histlc}

To investigate the long-term behaviour of J0541, the archives of survey projects were examined. 
The historical light curve from ASAS-SN~\citep{ASASSN1,ASASSN2}, spanning approximately 13 years, was extracted.
A previous outburst is seen in ASAS-SN data around 2013-10-24. The peak of the 2013 outburst was likely missed due to a poorer cadence of ASAS-SN at that time. This data allows a preliminary estimate of the supercycle duration of about 12 years. 

\begin{figure}[h]
\centering
\includegraphics[width=\textwidth, angle=0]{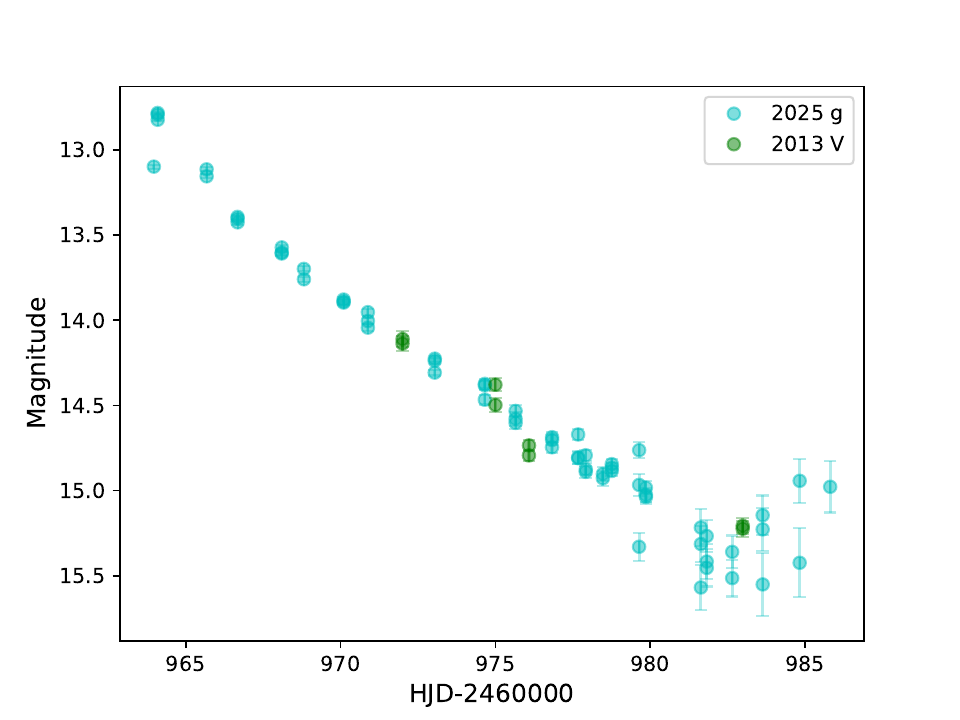}
\caption{ASAS-SN data for 2025 and 2013 outbursts of J0541, time-shifted for best fit.}\label{ASASCOMP}
\end{figure}

A combined representation of 2025 and 2013 light curves reveals an interval of 4382 days. The aligned light curves of both outbursts from the ASAS-SN data are shown in Fig.~\ref{ASASCOMP}. ATLAS~\citep{ATLAS_Main} data indicate the first detection in the 2025 outburst at MJD 60963.505. The last non-detection was at MJD 60962.0563.

ZTF DR23~\citep{ZTF} data were retrieved using the SNAD viewer tool~\citep{SNAD}. No historical outbursts were found in this data release. Each filter provides just over 30 photometric measurements with relatively large uncertainties, spanning approximately seven years. The low cadence and large photometric uncertainties prevent a meaningful search for or constraint of the orbital period.
ZTF DR24 includes several measurements of the 2025 outburst obtained near maximum light. These data were used to estimate the $g-r$ colour index at peak.

We analysed photometric data collected by the TESS mission~\citep{TESS} in Sectors 6, 32, 33, and 98. 
To extract TESS photometry, we implemented a custom pipeline~\citep{Tess_pipeline} based on the \textit{Lightkurve} library~\citep{Lightkurve}. We retrieved cutouts centred on the target coordinates and performed aperture photometry using a manually defined binary mask. We subtracted the background, estimated using Lightkurve's methods. Slowly varying trends, assumed to be instrumental, were removed by fitting and subtracting a polynomial from the light curve. The resulting light curve was then normalised.


We detected no outbursts in the TESS data, although an outburst with an expected brightness of about $13^m$ should have been clearly detectable in the TESS cutouts.

We searched for a period in quiescence, although J0541 is an extremely faint object for TESS and lies within the halo of a brighter neighbouring star in the TESS cutouts. We therefore combined the data from all sectors into a single dataset to improve the sensitivity of the period search. The results are presented in Section~\ref{Discuss}.


\subsection{Search for historical outbursts in archival photographic plates}
\label{photoplates}
We searched archival photographic plates for evidence of earlier outbursts.

Scanned plates were accessed via the GAVO Data Center\footnote{\url{http://dc.g-vo.org}} services. Plates were selected using a limiting magnitude threshold of $m_B = 13.9$ mag based on APASS photometry (\citep{APASS}). Our primary statistical sample consists of 219 plates spanning a 39.3-year baseline (1934–1974). We also examined three isolated plates from 1901, 1902, and 1910; the source was found to be in a quiescent state on each of these dates.

No outbursts were identified in this archival sample. Nevertheless, the dataset permits a statistical assessment of the 12-year recurrence hypothesis and places a quantitative lower bound on the outburst recurrence period.

\begin{figure}[htp]
\centering
\includegraphics[width=\textwidth]{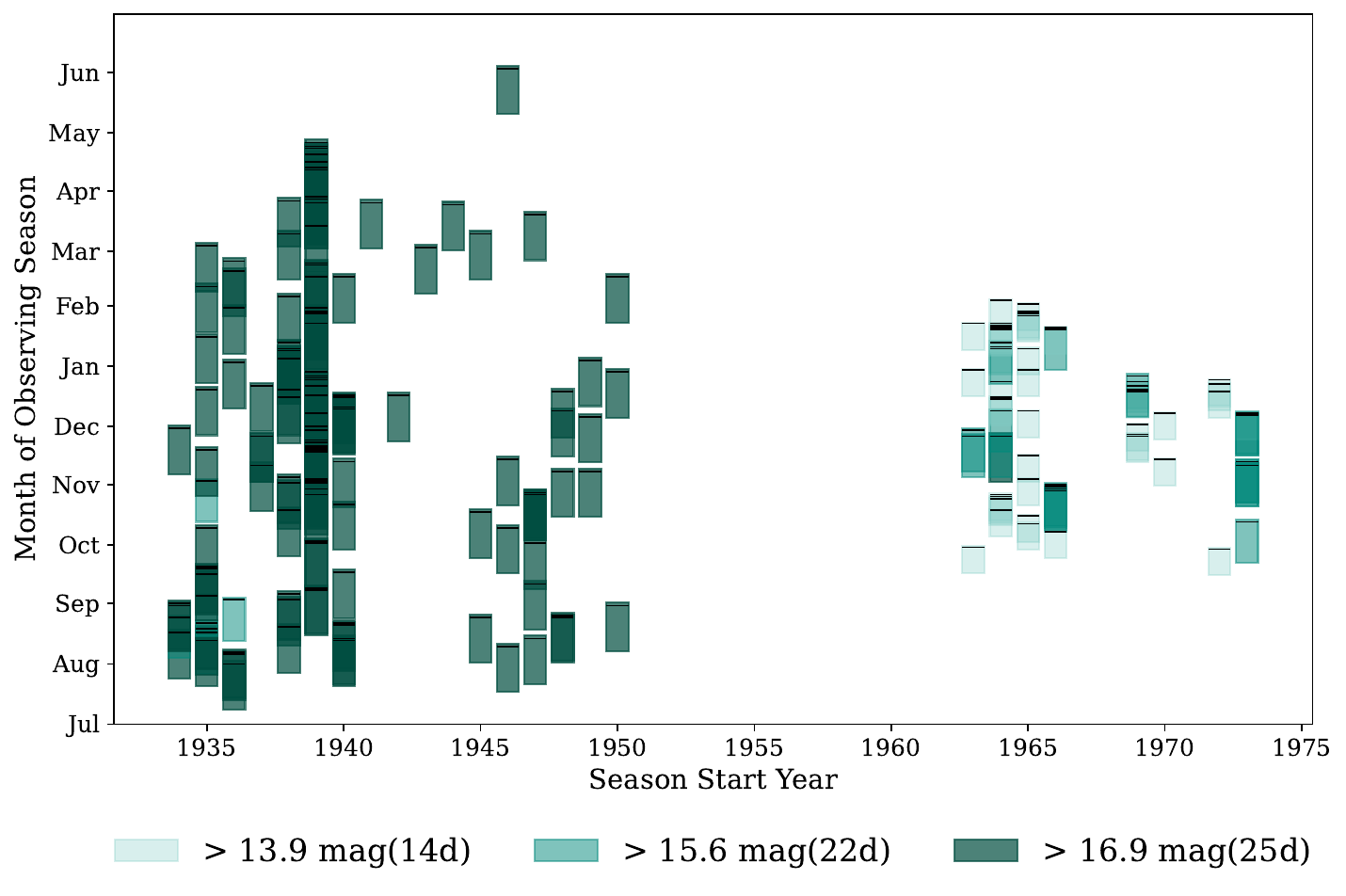}
\caption{Archival photographic plate coverage. The archival distribution is folded into a single observing season starting on 15~July. Each horizontal bar represents the asymmetric detectability window for an individual plate. The windows are calibrated using the recent outburst profile (0.1~mag~d$^{-1}$ decline), resulting in substantially shorter detectability during the rapid rise phase and longer visibility intervals (14--25~days) during the subsequent decline. The varying bar lengths reflect differences in the limiting magnitudes of the photographic plates.}
\label{coverage}
\end{figure}

The archive provides an effective non-overlapping coverage of 2251 days, corresponding to a surveillance completeness of 15.7 per cent (Fig.~\ref{coverage}). To account for the star's annual visibility cycle, the time axis is folded into an observing season commencing on 15 July.

To estimate the detection probability as a function of recurrence period, we performed a Monte Carlo simulation with stochastic cycle lengths. Each trial generates a synthetic outburst history in which successive outbursts are separated by recurrence intervals subject to 50 per cent Gaussian jitter. The initial epoch is drawn uniformly over one cycle. 

Detection is assessed individually for each plate using its asymmetric detectability window. Window widths are derived from the plate magnitude limit. This approach captures the quasi-periodic character of cataclysmic variable outbursts without assuming strict periodicity.

The simulation excludes recurrence cycles shorter than 2.6 years at the 95 per cent confidence level. The probability of detecting at least one outburst reaches 50 per cent at a recurrence cycle of 9.7 years. For the hypothesised 12-year cycle, the detection probability is approximately 0.43; non-detection is therefore statistically unsurprising even if the star is genuinely recurrent on that timescale. 

The absence of a high-frequency cycle makes a classification as an SU UMa-type dwarf nova unlikely.

\section{Follow-up Observations}
\label{Observ}
Following the discovery of the outburst, photometric observations of J0541 were initiated. The observations were carried out using several small telescopes located around the world to ensure continuous coverage of the event. The telescopes participating in the observing campaign are listed below.

A significant part of the monitoring photometric observations was obtained using the Newtonian telescope at CrAO, mounted on the old Sintez telescope. Newtonian telescope has an aperture of 350 mm and an effective focal length of 1500 mm. The system is equipped with a QHY600M camera and a CFW3XL wheel with SDSS $griz$ photometric filters. 

Photometric monitoring was also conducted at the Remote Observatory Atacama Desert (ROAD) in San Pedro de Atacama, Chile~\citep{ROAD}, using a Celestron C14 (35 cm diameter) telescope with a carbon tube operating at f/7 and a QHY600M CMOS camera.

The 20-inch PlaneWave CDK telescope at Dubbo Observatory was also used. It is equipped with an SBIG STL-6303 CCD camera. Exposure times were 60 seconds with $2\times2$ binning.

To improve photometric accuracy, observations with these instruments were conducted in integrated light.

A set of observations was also obtained with the 14-inch f/7.7 Aplanatic Schmidt-Cassegrain telescope at Al-Khatim Observatory, equipped with a ZWO ASI2600MM Pro camera. Observations were carried out in the $V$ filter with 120-second exposures and $2\times2$ binning.

Observations from the VSNET network~\citep{VSNET} were also included.

All images were bias-, dark-, and flat-field corrected. Photometry was performed using \textit{AstroImageJ}~\citep{AiJ}, with field stars used as comparison stars. Comparison-star magnitudes were taken from the APASS DR9 catalogue~\citep{APASS}. Data from different observatories were combined by applying vertical shifts to match the ROAD and CrAO reference levels in such a way that the mean levels of the light curves, obtained simultaneously in the same filter but at different observatories, coincide.

\section{Outburst light curve}
\label{Outb}
\begin{figure}[h]
\centering
\includegraphics[width=\textwidth, angle=0]{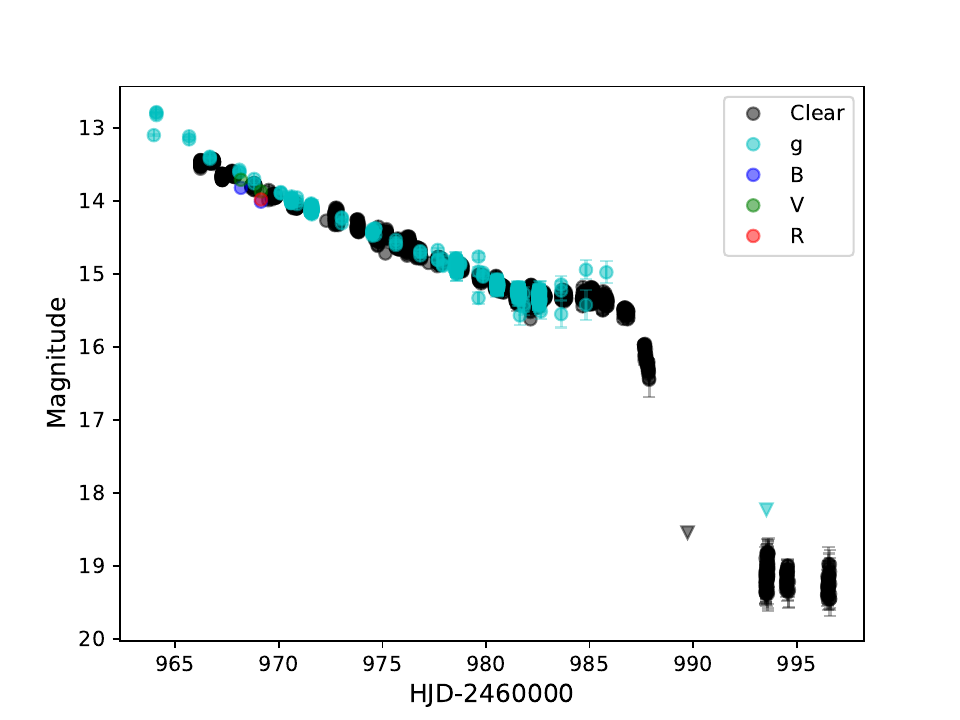}
\caption{Combined light curve of J0541 from all observations. All data are vertically shifted toward the reference levels (ROAD for Clear, CrAO for g).}\label{LC}
\end{figure}

A light curve covering more than 20 days of continuous observations was obtained, as shown in Fig.~\ref{LC}. The outburst amplitude is approximately $7^m.88$. 

The object exhibits a light-curve shape typical of WZ Sge-type dwarf novae: an initial roughly linear decline, followed by a plateau, a rapid drop in brightness, and finally a gradual decline towards quiescence. Rebrightenings, which are observed in some WZ Sge-type dwarf novae~\citep{EGCnc, LipCV}, were not detected. This behaviour has also been reported in several WZ Sge-type systems~\citep{V2466, ASASSN-19oc, J2017}.

Hereafter, dates are given as JD$-2460000$.
The superhumps became clearly detectable after JD 971 (see Fig.~\ref{OCplot}), increasing in amplitude to $0^m.25$ at JD 973 and then decreasing.


Such outburst light curves, showing an approximately constant decline in the mean brightness followed by a plateau during superhump stage B, and then with a dramatic fading, are common among WZ Sge-type dwarf novae~\citep{V844, ASASSN-24hd, V627}. 

\subsection{Periodic modulation}
\label{Mod}
\subsubsection{Methods}
\label{ModMethods}
\begin{figure}[h]
\centering
\includegraphics[width=\textwidth, angle=0]{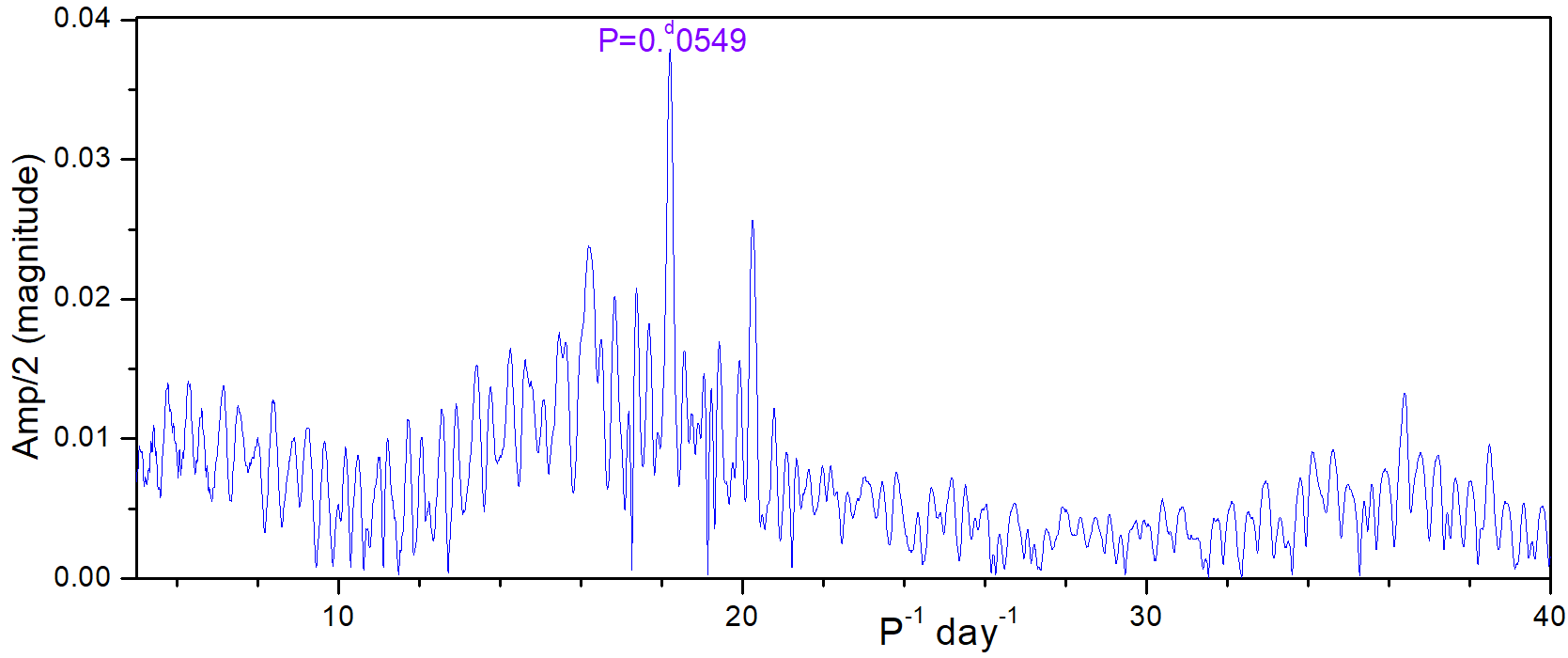}
\caption{Periodogram for superhumps of J0541.}\label{SHper_all}
\end{figure}

To search for the mean period value of the superhumps, we used the Deeming~\citep{Deeming} and Lafler-Kinman~\citep{LKinm} methods implemented in the \textit{WinEFK} program~\footnote{\url{https://www.vgoranskij.net/software/WinEFengVers2015-09-08.zip}}. The average period value for the JD range 971-979 is $0.0549\pm0.0001$ days, for the JD range 981-987 it is $0.0551\pm0.0001$ days. The difference between the period values obtained by the two methods is $0.00003$~days for the first interval and $0.00010$~days for the second. These discrepancies are commensurate with the precision we have specified, so we conclude that both methods yield the correct period value. This may indicate an increase in the superhump period over time. Periodogram for the first interval is shown in Fig.~\ref{SHper_all}.

However, the superhump period of WZ-type stars is changing slowly during the B stage and is approximately constant during the A and C stages of a superoutburst. In most cases, it increases linearly, but in others, a decrease in the period is observed (See Table 2 in~\cite{Kato09,2017PASJ...69...75K,2020PASJ...72...14K}).

This process can be studied more precisely by analysing the O-C values for individual superhump extrema. If the period changes linearly over time during the B stage, the O-C curve over time should have a parabolic shape. To analyse the period rate change, typically, the $Pdot=\Dot{P}/P$ value is calculated.


To determine the timing of individual maxima, we applied Gaussian Process (GP) regression. This method has already been used in light-curve analyses in \citep{Castro2018} and \citep{Trevisan2023}.

Unlike fixed analytical models, GP regression does not assume a fixed functional form. This makes the GP method well-suited for noisy, irregularly sampled data with asymmetric outburst shapes. We determined the time of maximum flux directly from the GP mean. To propagate uncertainties into the time domain, we used a posterior sampling approach: we drew 300 realisations of the light curve from the GP posterior and identified the maximum of each realisation. The standard deviation of these peak times was adopted as the uncertainty for the timing of the maximum.
The GP regression was implemented using the Python scikit-learn library (\citep{pedregosa2011scikit}).

\begin{figure}[h]
\centering
\includegraphics[width=\textwidth, angle=0]{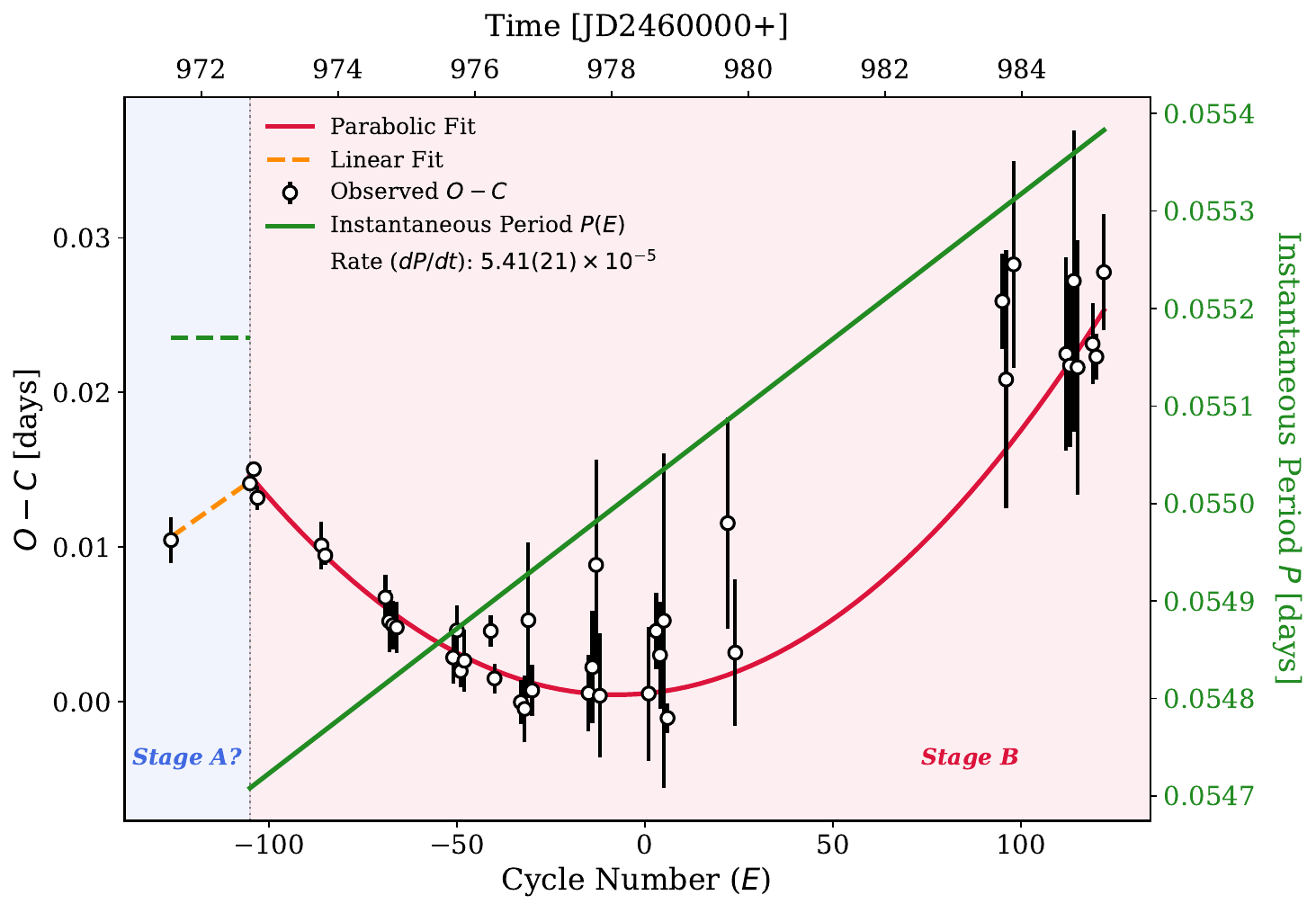}
\caption{O-C diagram for ordinary superhumps and their fits: linear for stage A (orange dashed line) and parabolic for stage B (red solid line). The green solid line represents the change in period during stage B versus the cycle number, with its corresponding axis shown on the right in green. The upper axis is labelled in calculated Julian Dates.} \label{OCplot}
\end{figure}

The O-C diagram for J0541 (Fig.~\ref{OCplot}) was constructed using an initial reference period of $0.055$ days. The diagram shows a characteristic parabolic shape in the JD range 2460972.5-2460980, indicating that superhumps in the B stage were observed.
Similar evolution of superhumps has been observed in many dwarf novae~\citep{V627,ASASSN-24hd,ASASSN-19oc}.

We fitted the O-C residuals using a weighted quadratic least-squares with the \textit{Astropy} \textit{Polynomial1D} package~\citep{Astropy1}.
The fit was weighted by the inverse variance of the timing errors ($w_i = 1/\sigma_i^2$). The resulting parabolic trend is consistent with a constant rate of period change during the outburst, allowing the period derivative, $P_{\rm dot}$, to be determined directly from the quadratic coefficient.

\begin{figure}[h!]
\centering
\includegraphics[width=\textwidth, angle=0]{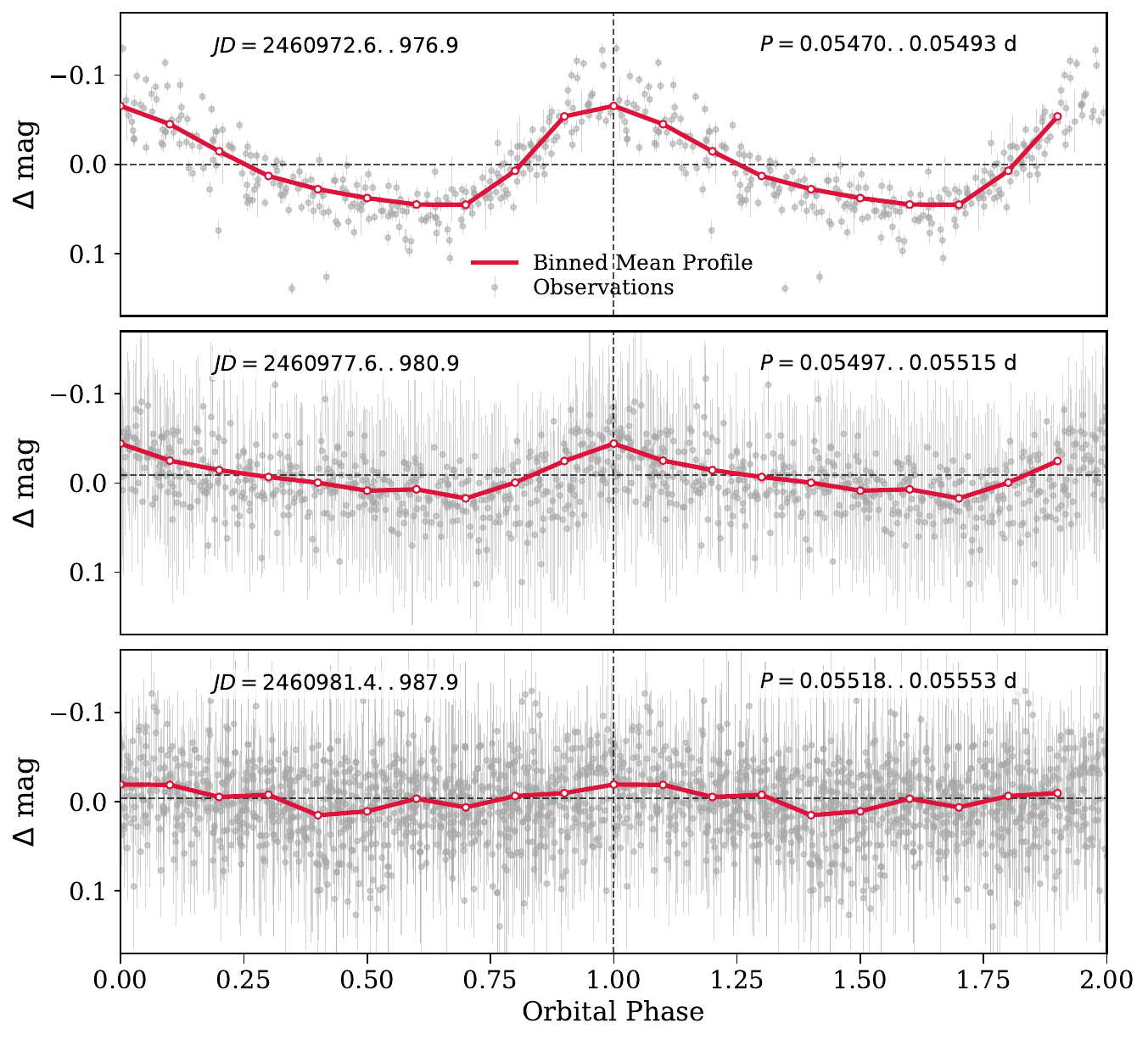}

\caption{Folded light curves for three time intervals. Folding was performed to account for the period change. The wave amplitudes for the three intervals differ. The corresponding signal significance is estimated at $21\sigma$, $12\sigma$ and $9\sigma$ for the first, second, and third intervals, respectively. For an explanation of the signal significance, see the \ref{ModMethods} section. 
} \label{three_lc}
\end{figure}

Figure~\ref{three_lc} presents the phase-folded light curves for three consecutive intervals. In each interval, the phases were calculated using the quadratic ephemeris derived from the parabolic fit to the $O-C$ diagram. For each observation time $t$, the corresponding cycle number $E$ was obtained by solving $$t=T_0+P_0E+aE^2,$$ where $T_0$ and $P_0$ are the reference epoch and period. The phase was then computed as the fractional part of $E$.

To quantify the significance of the superhump signal, we applied the Analysis of Variance (AoV) method of Schwarzenberg-Czerny~\citep{AoV}.
The phase-folded light curve was divided into 10 equal bins. 
If a real periodic signal is present, the bin means will scatter around the grand mean significantly more than expected from the point-to-point scatter within bins.
The ratio of these two variances defines an F-statistic, from which a p-value can be derived. The p-value quantifies the probability that pure noise could produce the observed phase-dependent pattern by chance. For easier interpretation, p-values were converted into equivalent one-tailed Gaussian significances, expressed in units of standard deviations ($\sigma$).

\subsubsection{Results of analysis}
\label{Results}
Extensive statistical analysis of $P_{\rm dot}$ variations has been carried out by Kato and collaborators. The results and their interpretation have been published in a series of ten papers. We cite the first and last papers in this series, as well as several additional works on this phenomenon~\cite{V627,ASASSN-24hd,ASASSN-19oc,Kato09,2020PASJ...72...14K,Marina}.

In Fig.~\ref{OCplot}, we present the O–C diagram of the superhump maxima. A green line shows the instantaneous superhump period as a function of time. This curve is obtained as the derivative of the parabolic O–C relation and therefore has a linear form during stage B. The corresponding period evolution (as a function of date or cycle number) is shown on the right-hand y-axis of the figure.

The derived period derivative is $P_{\rm dot} = (5.36 \pm 0.2)\times10^{-5}$, which is typical for this subclass of systems (see Fig. 8 in~\cite{Kato09}). In J0541, the superhump period increases over time.

The earliest reliable extremum (JD 2460971) deviates from the parabolic trend. To interpret this, the period evolution of J0541 (Fig.~\ref{OCplot}) can be compared with similar behaviour in other systems of this type (see, for example, Figs. 3 and 33 of~\cite{Kato09}). In those systems, early observations associated with stage A follow a similar track and deviate from the parabolic stage B evolution.

By analogy with SU UMa-type systems, we assume that at JD 2460971 the system was still in stage A. The corresponding period is $P_{\rm sh} = 0.05518$ days, which was determined from the O-C diagram via a linear fit to two nights of data (JD 2460971 and 2460972), and therefore the stage A identification should be considered tentative, although consistent with the typical behaviour of such systems. The linear fit to these two nights is shown in Fig.~\ref{OCplot} as a yellow dotted line.

We did not detect stage C and late superhumps because the system had significantly faded by the time these stages were expected.


Phase-folded light curves were constructed for three intervals within stage B. Phases were computed assuming a linearly changing superhump period (Fig.~\ref{three_lc}). The phase of maximum light remains close to zero in all intervals, while the amplitude and waveform evolve during stage B. The adopted intervals are (times are given as JD$-2460000$):
\begin{itemize}
\item 972.6–976.9
\item 977.6–980.9
\item 981.4–987.9 (end of observations)
\end{itemize}

Such evolution in amplitude, period, and stability of the superhumps during stage B is commonly observed in WZ Sge-type systems~\citep[etc.]{2015PASJ...67..108K,Kato09,Marina}.

Observations obtained before JD 2460971 do not show a reliable periodic signal. In WZ Sge-type systems, early superhumps with periods close to the orbital period are typically observed at this time. Their non-detection in J0541 may be due to observational uncertainties or a low system inclination, which reduces the observed modulation amplitude~\cite{WZ_rev}. A low inclination would also explain the lack of a detectable signal in quiescence.

\subsection{Return to quiescence}
\label{Quisc}
After the end of the main outburst, observations were obtained during the return to quiescence. As J0541 became fainter than $18^m$, the 1.88-m telescope at Kottamia Observatory~\citep{1986Ap&SS.118...87I} was used for photometric monitoring. The observations were carried out with the KFISP multifunctional instrument~\citep{KFISP} in unfiltered photometric mode. No reliable signal associated with superhumps or orbital modulation was detected due to the faintness of the source and strong sky background contamination at the observing site.


\section{Discussion}
\label{Discuss}
In the previous sections, we determined several observational properties of J0541, including its photometric behaviour during the outburst, the outburst amplitude, the recurrence interval between outbursts, the evolution of the superhump period, and the period-change rate $P_{\rm dot}$.
These results can be used to infer several physical parameters of J0541.

\subsection{Orbital period}
The orbital period, $P_{\rm orb}$, is one of the fundamental parameters of a cataclysmic variable, as it enables the derivation of many other physical properties. We first attempted to determine it directly from observations before resorting to empirical relations.

\subsubsection{Direct observational determination of the orbital period}

The orbital period can be measured either from quiescent photometry or from early superhumps, whose period is nearly equal to the orbital period in SU UMa stars~\citep{WZ_rev}. However, no early superhumps were detected (Section~\ref{Results}). 

We therefore searched for periodicity in quiescence. Our observations with the 1.88-m telescope at the Kottamia Astronomical Observatory (see Section~\ref{Quisc}) did not reveal any reliable periodicity.

\begin{figure}[h]
\centering
\includegraphics[width=\textwidth, angle=0]{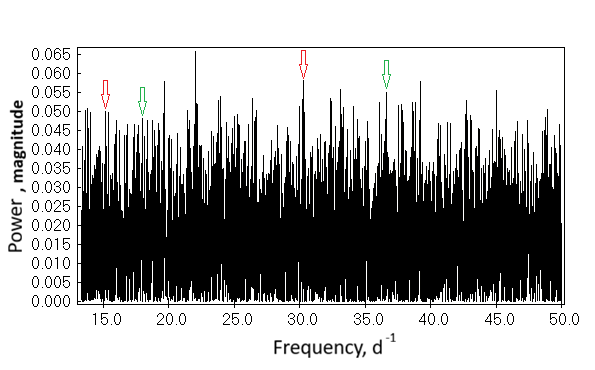}
\caption{Deeming periodograms constructed from TESS data, arrows indicate possible orbital signal (green arrow) and half-period harmonic (red arrow).}\label{tesspg}
\end{figure}

As discussed in Section~\ref{histlc}, the TESS photometry of J0541 is also unreliable. Nevertheless, the TESS dataset is extensive and was obtained with a high cadence, so we attempted to search it for periodicity. Using the \textit{WinEFK} program, which implements the methods of Deeming \citep{Deeming} and Lafler-Kinman \citep{LKinm}, we detected an extremely weak signals with a period of $\sim 0.066$ and $\sim 0.055$ days, which could be the characteristic orbital signal of a quiescent dwarf nova. Initially, we looked for peaks corresponding to the half-period harmonic, since the Deeming method is sensitive to sinusoidal signals, whereas the light curves of dwarf novae in quiescence typically exhibit a double-peaked shape~\cite{Krussh, J0826}. The half-periods found were doubled. The $0.066$ day period is larger by about 20\% than the superhump period ($\sim0^d.055$) and is therefore unlikely to be related to the orbital motion of the system.  The period of $0.055$ days is essentially the same as the period of the positive superhumps and, accounting for measurement errors, could potentially correspond to the orbital motion of the system. The corresponding periodogram is shown in Fig.~\ref{tesspg}, where the $0.066$ day signal and its half-period harmonic is marked with a green arrow, while for $0.055$ day signal arrows are red. The corresponding peak lies at the noise level, which provides an additional argument for the unreliability of this period.

\subsubsection{From empirical correlations}
Since the orbital period could not be measured directly, we attempted to infer it using empirical relations.

The first two estimates are based on the superhump period measured at the beginning and at the end of stage B. From the analysis presented in Section~\ref{Mod}, we obtained $P_{\rm sh}=0.05471(3)$ days for the beginning of stage B and $P_{\rm sh}=0.05518(6)$ days for its end (see Fig.~\ref{OCplot}). Substituting these values into Eqs.~1 and 2 of \citet{Kato09} yields orbital periods of $P_{\rm orb}=0.0540(4)$ and $P_{\rm orb}=0.0539(3)$ days, respectively. The two values are in good agreement.

The third approach is based on the superhump period excess,

$$\epsilon = \frac{P_{\rm sh}}{P_{\rm orb}} - 1.$$

The superhump period $P_{\rm sh}$ is known from observations, whereas $\epsilon$ can be derived from the measured value of $P_{\rm dot}=5.36\times10^{-5}$ using empirical relations. 

Namely, the value of the period excess $\epsilon$ can be obtained from $P_{\rm dot}$--$\epsilon$ relation (Eq.~6 or Fig.~35 of \citet{Kato09}), giving $\epsilon = 0.019(3)$. Finally, substituting $\epsilon$ into the definition above yields an orbital period of $P_{\rm orb} = 0.0540$ days.

The three estimates are mutually consistent. We therefore adopt their average value,
$P_{\rm orb}\approx0.0540$ days, as the orbital period used in the following analysis.

\subsection{System parameters}
The adopted orbital period enables us to estimate several fundamental parameters of the binary system.

The mass ratio $q$ can be estimated from $P_{\rm dot}=5.36(20)\times10^{-5}$ using Eq.~6 or Fig.~21 of \citet{2015PASJ...67..108K}, which yields $q = 0.083(7)$.

The component masses are unknown. As an initial approximation, we can adopt the average white dwarf mass found in similar systems: $0.80 (\pm0.15) M_{\odot}$. Using the mass ratio $q = 0.083(7)$, we obtain a mass for the secondary component of $M_2 = 0.066(14) M_{\odot}$. Using these component masses and applying Kepler-Newton's third law, we obtain a binary separation of $a=0.58(3)R_{\odot}$.

\subsection{Distance}

Constraints on the distance to J0541 were discussed in Section~\ref{Gaiadist}, where the Gaia astrometric parallax is reported as $1.6186\pm0.9628$ mas, which is too uncertain for a reliable direct distance estimate. The Gaia EDR3 distance catalogue provides two solutions: a geometric distance of $\sim4000$ pc, which is clearly unrealistic for this object, and a photogeometric distance of $494.39^{+18.85}_{-9.93}$ pc, which appears more reliable.

An independent estimate of the distance can be obtained by treating the system during outburst as a standard candle.
\citet{CV_absmag} showed that the absolute magnitude at the maximum of the outburst in cataclysmic variables is correlated with the orbital period. Using the adopted orbital period of $P_{\rm orb} = 0.0540$ days and Eq.~5 and Fig.~1 of \citet{CV_absmag}, we obtain an absolute magnitude at outburst maximum of $(M_v)max=4.58\pm0.15$.
Combining this value with the observed maximum magnitude $V_{ max}=12^m.99$  and the interstellar extinction $A_v=0.025$, we derive a distance of $470\pm30$ pc from the distance modulus. This value is in good agreement with the photogeometric distance of $\sim495(15)$ pc and therefore supports adopting it as the most reliable estimate of the distance to J0541.

The quiescent absolute magnitude, derived from the outburst maximum value $(M_V)_{\max}=4.58\pm0.15$ and the observed outburst amplitude of $7^m.88g$, is $M_{V,\rm {qui}}=12.43 \pm 0.15$.

\subsection{Evolutionary status}
Thus, we obtain a probable orbital period of $P_{\rm orb} = 0.0540$ days and a distance to the system of approximately $495$ pc. The masses of the white dwarf and the secondary star were estimated as $\sim0.8$ and $0.066\,M_{\odot}$, respectively. The absolute magnitude of the system varies from $M_V \approx 12.4$ in quiescence to $M_V \approx 4.4$ at outburst maximum.

The low mass of the secondary component ($0.066\,M_{\odot}$) may indicate that it is a brown dwarf. This suggests that J0541 could be a candidate period bouncer system. Period bouncers are cataclysmic variables that, due to angular momentum loss via magnetic braking and gravitational radiation~\citep{1981ApJ...248L..27P}, evolve toward a minimum orbital period (about 80 min) and subsequently evolve back toward longer periods once the donor becomes degenerate~\citep{1998PASP..110.1132P,1999MNRAS.309.1034K}. Although theoretical models predict a large population of such systems~\citep{2018MNRAS.478.5626B,2023A&A...679L...8S}, only a small number have been observationally confirmed~\citep{2023MNRAS.525.3597I,2023MNRAS.524.4867I,2020MNRAS.494.3799P}. Detailed studies of confirmed period bouncers remain rare~\citep{EZ1,EZ2,J1057,LipCV}, making the identification of additional candidates important for constraining evolutionary models.

The combination of a large superoutburst amplitude ($\sim7.9$ mag), the absence of normal outbursts typical of SU UMa systems, the short orbital period, and the possible presence of a brown dwarf suggests that J0541 is more consistent with the SU/WZ subtype than with a classical SU UMa-type dwarf nova.

\section{Conclusions}
\label{Concl}

We presented photometric observations and analysis of the dwarf nova TCP~J05415572$-$2308340, discovered by the New Milky Way survey. The main results of this work are summarised below.

\begin{enumerate}
\item TCP~J05415572$-$2308340 is classified as a WZ Sge-type dwarf nova. The 2025 superoutburst had an amplitude of approximately $7^m.88$.

\item The quiescent absolute magnitude is $M_V\approx12^m.4$, while the absolute magnitude at outburst maximum is $M_V\approx4^m.6$. ASAS-SN observations suggest a superoutburst recurrence time of about 12 years. The archival photographic observations are consistent with this estimate.

\item During stage B, the superhump period increased nearly linearly from $0^d.0547$ to $0^d.0554$, with a mean value of $P_{\rm sh}=0.0550$ days. The corresponding period-change rate is $P_{\rm dot}=(5.36\pm0.20)\times10^{-5}$.

\item Using empirical relations, we estimated the orbital period to be $P_{\rm orb}\approx0.0540$ d.

\item The derived binary parameters are $M_{\rm rd}\approx0.066\,M_\odot$, $M_{\rm wd}\approx0.8\,M_\odot$, and $q\approx0.083$. Distance between components is $a = 0.58R_{\odot}$.

\item The low donor mass suggests that J05415572$-$2308340 is a candidate period bouncer.
\end{enumerate}










\section*{Declaration of competing interest}
The authors declare that they have no competing interests.

\section*{Acknowledgements}
The authors express their sincere gratitude to the Gravity Frontiers Foundation for supporting the team and this research. A.Tarasenkov acknowledges the support of the Foundation for the Development of Theoretical Physics and Mathematics BASIS (project 25-2-1-39-1). Part of this work was supported by the Slovak Research and Development Agency under contract No. APVV-24-0160 and by Vedeck\'{a} grantov\'{a} agent\'{u}ra (VEGA) No 2/0003/25 and under the stste assignment of Lomonosov Moscow State University (S.Y.S.). The authors acknowledge Dr V.P. Goranskij for providing access to WinEfk software. The study of A.~N.~Tarasenkov conducted under the state assignment of INASAN. We thank the anonymous reviewer for their careful reading of the article and for their helpful comments.


\bibliographystyle{elsarticle-num-names}
\bibliography{refbib}

\end{document}